# Electronic Noise Inhibition in Charge-Density-Wave Nanowires

Jonas O. Brown[1,2,*], Maedeh Taheri[1,2,*], Subhajit Ghosh[1,2], Nicholas R. Sesing[3], Temitayo Oluwadara[3], Tina T. Salguero[3], Roger K. Lake[4], and Alexander A. Balandin[1,2,5,♦]

[1]Department of Materials Science and Engineering, University of California, Los Angeles, California 90095 USA

[2]California NanoSystems Institute, University of California, Los Angeles, CA 90095 USA

[3]Department of Chemistry, University of Georgia, Athens, Georgia 30602 USA

[4]Department of Electrical and Computer Engineering, University of California, Riverside, California 92521 USA

[5]Center for Quantum Science and Engineering, University of California, Los Angeles, California 90095 USA

[*] Contributed equally to this study.

[♦] Corresponding author: balandin@seas.ucla.edu ; https://balandin-group.ucla.edu/

# Abstract

We investigate low-frequency electronic noise in nanowire conductors made of four quasi-one-dimensional charge-density-wave materials: $NbS_3$, $o$-$TaS_3$, $NbSe_3$, and $K_{0.3}MoO_3$. These materials exhibit substantially different charge-density-wave transition temperatures and electronic band structures. We find that the normalized current noise spectral density, $S_I/I^2$, decreases strongly as collective transport by the sliding electron–phonon condensate becomes well established ($I$ is the current). In all materials, the noise decreases below its level in the low-bias regime, where electrical transport is due to normal charge carriers. The noise suppression persists with increasing bias over the investigated range, without evidence of saturation. The observation of this effect in all studied materials indicates that noise inhibition is a general characteristic of the established sliding condensate regime rather than a consequence of a particular electronic band structure. We interpret the noise inhibition within a two-channel transport model, in which the increasing collective current reduces the relative contribution of normal-carrier fluctuations, while the spatially correlated dynamics of the sliding electron–phonon condensate suppress intrinsic collective-current noise. These findings suggest that a strongly correlated electron-phonon condensate in charge-density-wave nanowires can be used for low-noise signal transmission in next-generation nanoscale interconnects.

**Keywords:** electronic noise; 1/f noise; broadband noise; charge density waves; electron-phonon condensate; quasi-one-dimensional materials; nanowires; interconnects

# 1. Introduction

Low-frequency electronic noise, commonly referred to as flicker or excess noise, imposes fundamental and practical limitations on the performance of electronic devices and systems. It degrades signal integrity and phase stability in communication systems, reduces the sensitivity and resolution of sensors and detectors, and limits coherence in quantum devices [1, 2]. The spectral density of this noise typically follows a 1/f dependence over a broad frequency range, occasionally exhibiting Lorentzian features superimposed on the 1/f background (f is the frequency) [3]. Owing to its inverse-frequency dependence, flicker noise becomes increasingly significant at longer observation times, limiting the achievable signal-to-noise ratio and measurement precision [4, 5]. The continued miniaturization of semiconductor devices further exacerbates this problem, as reduced device dimensions and smaller numbers of charge carriers generally increase the relative magnitude of low-frequency fluctuations [5]. Low-frequency noise can also contribute to signal fluctuations and timing instability in the increasingly complex interconnect networks of complementary metal-oxide-semiconductor (CMOS) integrated circuits [6, 7]. In quantum information technologies, charge and flux noise are among the important mechanisms limiting qubit coherence and the sensitivity of quantum sensors [8–12]. These challenges motivate the search for unconventional materials and charge-transport mechanisms capable of suppressing low-frequency electronic noise and enabling improved signal integrity in future electronic and quantum technologies.

Materials with charge-density wave (CDW) phases have recently attracted renewed attention [13-15]. In the context of CDW materials, the flicker noise is commonly referred to as broad-band noise (BBN) to distinguish it from the narrow-band noise (NBN), a term used to describe the alternating current associated with the collective current component of the sliding CDWs [16-19]. The early investigations of BBN found that its spectral density follows a $1/f^{\gamma}$ dependence, with parameter $\gamma$ that can deviate from unity more strongly than in conventional metals [20-22]. The focus of the prior studies was on the CDW depinning region, where the CDW starts to slide and contribute to the total current [22-24]. The strong increase in BBN near the depinning point created the notion that the CDW conductors are rather noisy. A few studies examined the region beyond the depinning; however, they reported spectral density, or related characteristics, without normalization by the current, making it difficult to assess whether the normalized noise spectral density, $S_I/I^2$, returns to the noise level before the CDW depinning ($I$ is the current) [19, 25-28]. A more recent study of CDWs in individual nanoribbons of $o$-$TaS_3$ found that the noise, $S_I/I^2$, in the sliding regime saturates at a value slightly above the noise in the pinned regime [29]. Thus, past work has not shown a suppression of the flicker noise, *i.e*., BBN, in CDW materials below the levels of the noise of individual normal charge carriers.

The situation has changed recently. In a set of nanowire test structures made of $(TaSe_4)_2I$ and polytype II of $NbS_3$, we demonstrated a transport regime [30] where the normalized noise of the total current $I = I_N + I_C$ decreases below the noise level of the normal charge carriers, measured before the CDW depinning. Here $I_N$ is the contribution to the total current, $I$, of normal carriers, and $I_C$ is the contribution of the collective current of the sliding CDW electron-phonon condensate [30]. Because this material undergoes a transition to the incommensurate CDW phase at $T_P$ = 360 K [31], the noise reduction in $NbS_3$-II was achieved at room temperature (RT). We rationalized these results with a phenomenological model that described the experimental trends [30]. There is still no microscopic theoretical description of the intrinsic noise of the collective current of the sliding CDW electron-phonon condensate. However, the fact that the intrinsic flicker noise of the collective current of the strongly correlated electron-phonon condensate is lower than the noise of normal, individual charge carriers intuitively makes sense from general physics considerations. If the CDW slides coherently, the condensed electrons and the accompanying lattice distortion move together, with different regions maintaining a correlated phase evolution. Unlike individual normal electrons, which can undergo scattering by localized defects, the CDW responds to impurity potentials through collective phase deformations governed by the competition between elastic stiffness and pinning forces [32]. The elastic coupling of the CDW phase can distribute the influence of local impurities over a spatially correlated region. In the coherently sliding regime, such collective behavior may reduce the sensitivity of the CDW velocity to local, slowly fluctuating disorder, thereby suppressing low-frequency current fluctuations.

The fundamental science questions we ask now are the following: Is noise suppression limited to just a few specific materials, *e.g*., $(TaSe_4)_2I$ and $NbS_3$, or is it a more general characteristic of CDW conductors? Does the CDW material need to be fully gapped to reveal the noise suppression, or can nanowires made of partially gapped $NbSe_3$ also have a region of low noise if the test structure is properly optimized? Is the normalized noise scaling $S_I/I^2 \propto 1/I$ observed in $(TaSe_4)_2I$ and $NbS_3$ in the sliding regime predominant, or are other trends also possible? Answering these questions will help in developing a microscopic theory of intrinsic noise of a sliding electron-phonon condensate. It also may have implications for identifying alternative materials for future interconnects. To address these questions, we investigate the current-voltage (*I-V*) and low-frequency noise characteristics in nanowires of four different quasi-one-dimensional (1D) CDW materials: $NbS_3$, $o$-$TaS_3$, $NbSe_3$, and $K_{0.3}MoO_3$. Three of these materials develop a CDW energy gap below their Peierls transitions, whereas $NbSe_3$ remains metallic, with partial Fermi surface gapping associated with two successive CDW transitions [33-44]. We also compare our results with the characteristics of $(TaSe_4)_2I$ nanowires, extracted from the data reported by some of us earlier [30]. It is known that $(TaSe_4)_2I$ is a Weyl CDW semimetal [45-48], which provides an interesting comparison. One of the examined materials, $NbS_3$, in its monoclinic polymorph, *i.e*., polymorph II, hosts a CDW above RT [31, 37]. This diversity of CDW properties exhibited by materials with quasi-1D structural motifs provides the rationale for the selection of materials investigated in this study.

We start by providing some background information on these materials. They belong to three structural families. $NbS_3$ – II, $o$-$TaS_3$, and $NbSe_3$, are transition-metal trichalcogenides ($MX_3$), in which bilayers of edge-sharing trigonal prismatic chains, held together by van der Waals forces, pack into quasi-1D crystals. Figure 1 (a) illustrates the crystal structure of $NbSe_3$, which serves as a representative of the $MX_3$ family. $K_{0.3}MoO_3$, belongs to the molybdenum blue bronze family, $A_{0.3}MoO_3$ (A= K, Rb), characterized by slabs of edge-sharing $MoO_6$ octahedra linked through corner-sharing along the *b*-axis, with alkali metal ions located between the slabs (Figure 1 (b)) [49-52]. The Weyl semimetal $(TaSe_4)_2I$ belongs to the $(MX_4)_2I$ family and features chiral helical chains of covalently bonded Ta and Se, separated by weakly-coordinated iodide ions [45-48]. We used the data from the literature for this material to compare with the results obtained in this study. These materials exhibit substantially different CDW transition temperatures and electronic band structures. In Table I, we summarize known CDW characteristics for these materials, including the CDW transition temperature, $T_P$, the CDW wave vector, $q$, in reciprocal-lattice units, the CDW gap, $2\Delta$, and the CDW effective mass, $m^*/m_e$.

**Table I: Literature data on CDW parameters of the studied materials**

| Material | $T_P$ (K) | CDW wave vector | $2\Delta$ (meV) | $m^*/m_e$ | Ref. |
|---|---|---|---|---|---|
| $NbS_3$ – II | $T_{P0} \approx 470$<br>$T_{P1} \approx 360$<br>$T_{P2} = 150$ | $q_1$ (0.5, 0.298, 0)<br>$q_0$ (0.5, 0.352, 0) | ~ 172 | – | 38-40 |
| *o*-$TaS_3$ | 202 | (0.5, 0.125, 0.255) | ~ 120 | 940 | 33, 34, 42, 43 |
| $NbSe_3$ | $T_{P1}$: 138<br>$T_{P2}$: 57 | $q_1$ (0, 0.241, 0)<br>$q_2$ (0.5, 0.260, 0.5) | $T_{P1}$: 281<br>$T_{P2}$: 70 | $T_{P1}$: 270<br>$T_{P2}$: 117 | 33-35, 43 |
| $K_{0.3}MoO_3$ | 179 | $q_b = 0.748$ (100 K) | ~ 112 | ~ $10^4$ | 44, 51, 52 |
| $(TaSe_4)_2I$ | 248 | (0.045, 0.045, 0.085) | ~ 275 | ~ $10^4$ | 33, 34, 48 |

Owing to their quasi-1D crystal structure, all selected materials can be exfoliated into high-aspect-ratio nanowires. We fabricated four-probe and two-probe nanowire test structures by mechanically exfoliating onto Si/$SiO_2$, then performing electron-beam lithography and metal deposition in a cleanroom environment. The resulting test structures had channel thicknesses of 10 nm - 100 nm and lengths of 1 µm to 15 µm. Figures 1 (c) and (d) show the device schematic and microscopy image, respectively. The contact resistance was separated from the channel resistance by comparing two-probe and four-probe measurements. Temperature-dependent transport was measured in a cryogenic probe station under high vacuum using a semiconductor parameter analyzer. The resistance versus temperature was recorded at a small constant bias in the linear regime under automated temperature control. More details on the materials characterization, test structure fabrication and measurements are provided in the Experimental Section and Supporting Information.

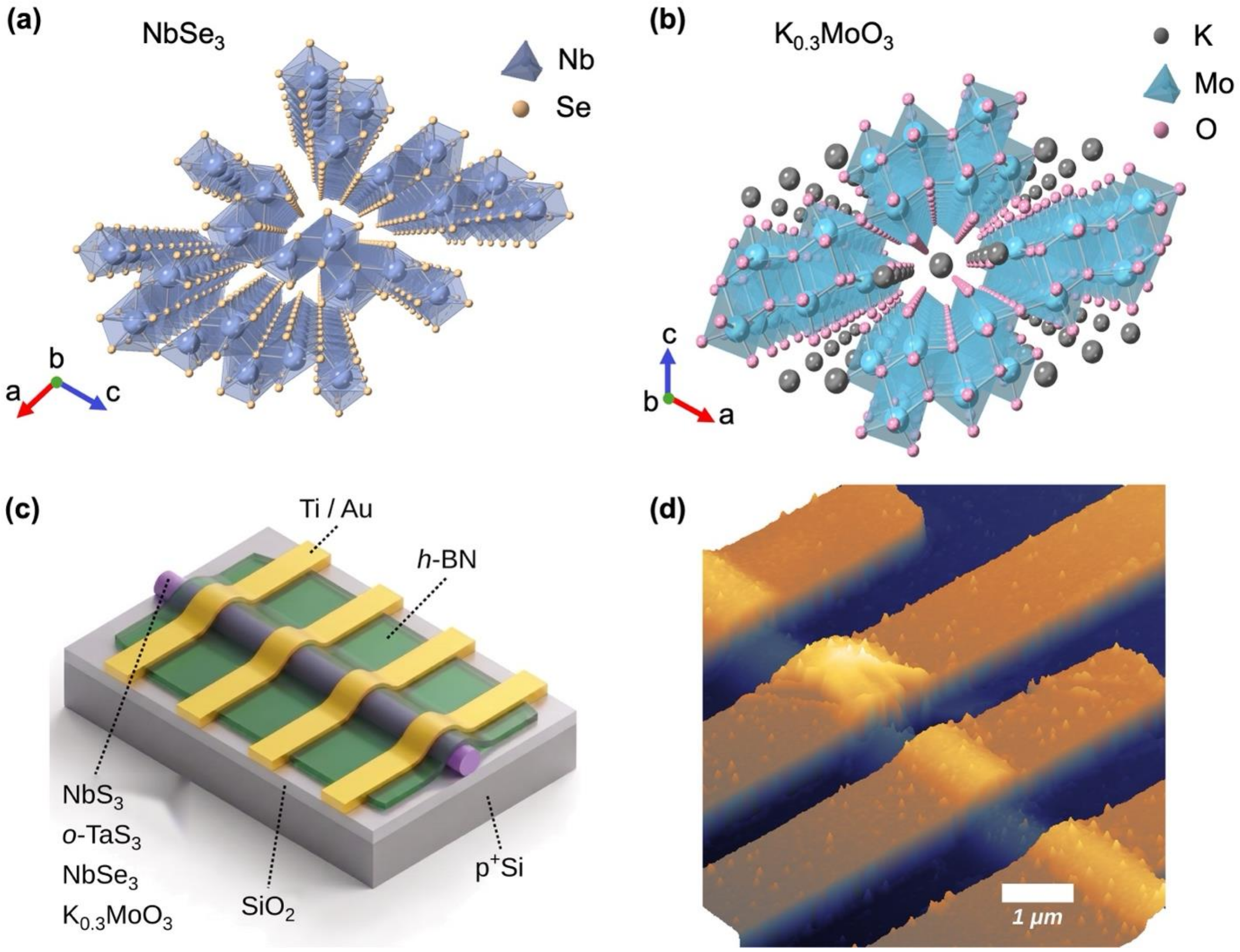

**Figure 1**: **Crystal structures and device schematic.** (a) Crystal structure of $NbSe_3$, representing the $MX_3$ family of quasi-1D materials. This view down its *b*-axis shows the arrangement of $NbSe_3$ chains into bilayers and the van der Waals gap between them. (b) Crystal structure of $K_{0.3}MoO_3$ viewed down its *b* axis, showing the arrangement of $MoO_6$ slabs and intercalated $K^+$ ions. (c) A schematic of the test structure with nanowire channels. (d) An atomic force microscopy image of a representative quasi-1D charge-density-wave test structure.

We characterize electronic noise by the normalized current noise spectral density, $S_I/I^2$, which measures the relative fluctuations of the current rather than their absolute magnitude. This allows one to *compare* noise in different materials and transport regimes independently of the average current. For conventional metals and electronic materials, the noise level is often characterized by the empirical relation, $S_I(f)/I^2 = \alpha_H/Nf^\gamma$ [1]. Here $N$ is the number of carriers, $\alpha_H$ is the Hooge parameter, and $\gamma \approx 1$. It is clear that $S_I/I^2$ provides a convenient metric to reveal functional dependence of noise on frequency or current. However, the absolute value varies with the device dimensions since $N$ is the total number of carriers in the channel. It is important to notice that for Ohmic conductors, under otherwise unchanged conditions, $S_I(f) \propto I^2$ and, therefore, $S_I(f)/I^2 \approx constant$. This is the familiar quadratic scaling of absolute current noise with bias, which follows from the fact that the current fluctuations are produced by fluctuations in conductivity or resistance. The normalized noise, $S_I/I^2$, establishes how quiet the electronic transport is relative to the current, while the absolute noise, $S_I$, helps distinguish the physical mechanisms responsible for the fluctuations. We summarized these noise fundamentals in order to facilitate the comparison with the noise of sliding CDWs, which is discussed below.

## 2. Results and Discussion

To describe CDW electron-phonon condensate sliding, we introduce the threshold voltage of the CDW depinning and onset of sliding, $V_T$. It is well known that BBN peaks near the depinning threshold, usually slightly above $V_T$ [30]. For all materials, we plot the bias voltage normalized by $V_{\mathrm{T}}$, which we determine from the $I$-$V$ characteristic as the bias at which the logarithmic slope, $\mathrm{d}(\ln I)/\mathrm{d}(\ln V)$, exceeds its value in the linear low-bias region by more than three times the scatter of that value. The noise level before CDW depinning has to be measured at substantially low bias, which introduces some data scatter. We use an average over several bias points before depinning to determine the noise limit of the normal electron conduction. To facilitate the discussion, in the $I$-$V$ characteristics, we normalize the total current, $I$, by the extrapolated normal-electron current, $I_{\mathrm{N}} = G_{\mathrm{N}}V$, where $G_{\mathrm{N}}$ is the conductance measured at low bias, before the depinning, and $V$ is the applied bias. Naturally, the linear extrapolation to determine the normal current component after the CDW depinning and onset of sliding is an approximation, which works for most materials but may become inaccurate for some where there is a strong interaction between CDW and normal electrons. When comparing noise data for different CDW materials, one should keep in mind that the absolute value may depend on the device size. The noise data presented below are measured at different temperatures, ranging from 100 K to 300 K, to ensure the proper phase for the CDW sliding.

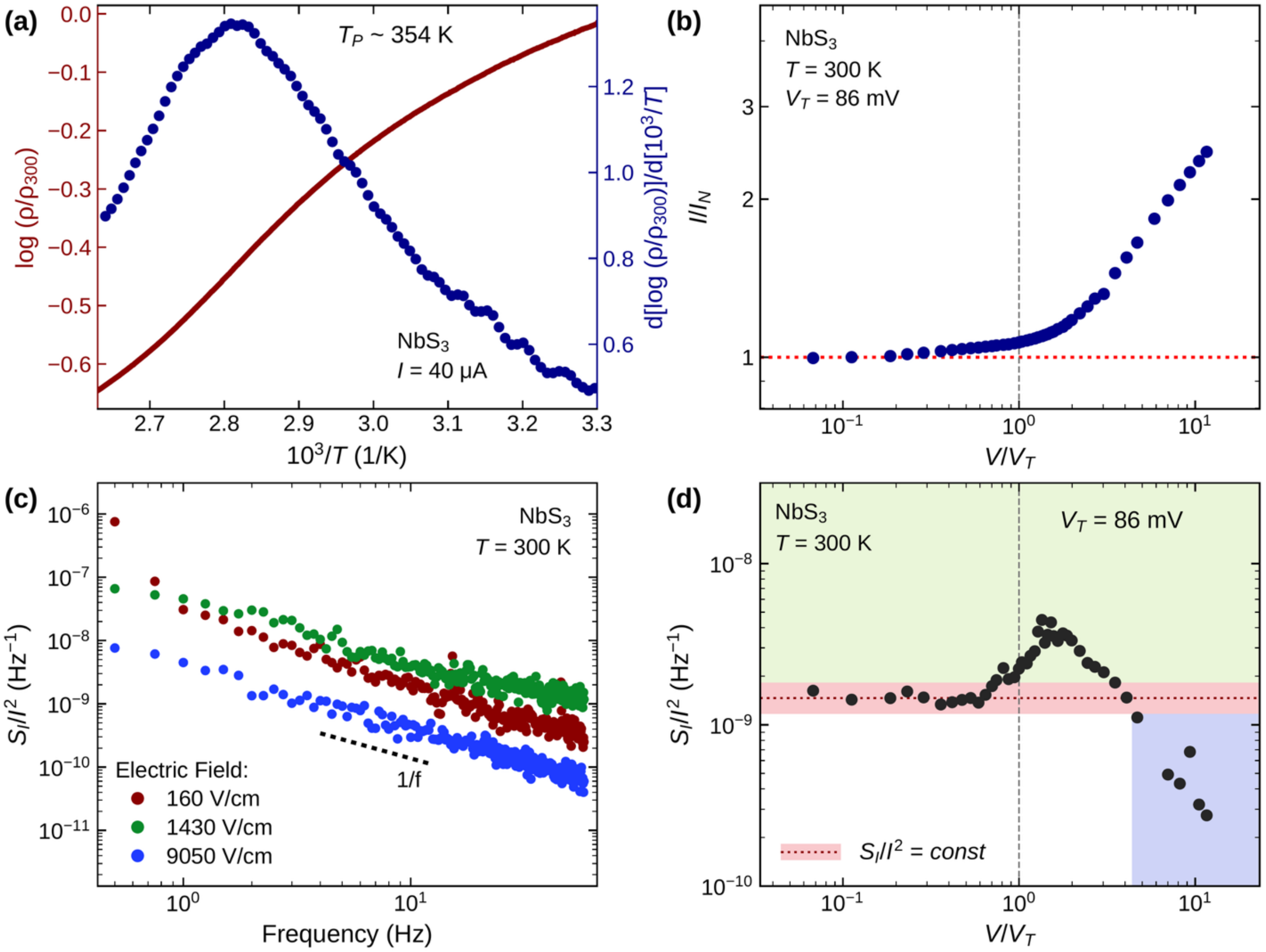

**Figure 2: Electronic transport and noise characteristics of $NbS_3$ nanowire structure.** (a) Log-normalized resistivity *vs.* $10^3/T$ of a nanowire device, measured at small current, with the differential log resistance, showing a charge-density-wave transition at $T_P$ ~ 354 K. (b) The normalized current, $I/I_N$, vs. normalized voltage, $V/V_T$, measured at 300 K, with $V_T$ = 86 mV. (c) The normalized noise spectral density, $S_I/I^2$, as a function of frequency at $V$ = 16 mV, 143 mV, and 905 mV ($V/V_T$ = 0.19, 1.7, and 10.5), i.e., in the pinned state, in the depinning region, and in the sliding regime. The corresponding electric fields are indicated in the labels. (d) The normalized noise spectral density *vs.* normalized voltage, $V/V_T$. The red band shows the normal-carrier limit, measured at small bias voltage; the blue shaded region indicates the region where the noise is below the normal-carrier limit.

We start with $NbS_3$, which, in its monoclinic polymorph, exhibits a CDW phase above RT [31, 37, 38, 53]. The normalized resistivity and its logarithmic derivative with respect to $10^3/T$, recorded at a small current of 40 µA (Figure 2 (a)), place the Peierls transition at $T_{P1} \approx 354$ K; below it, the resistance is activated, with a gap of approximately $2\Delta \approx 0.17$ eV [38]. The same study suggested that $NbS_3$-II may be only partially gapped between $T_{P1}$ and $T_{P2} \approx 150$ K, where excess electrons that are not gapped at $T_{P1}$ remain [38]. Figure 2 (b) shows the normalized *I-V* characteristics, plotted as $I/I_N$ *vs.* $V/V_T$. It is taken at 300 K and clearly shows the onset of nonlinear conduction. The noise spectra measured at 160 V/cm, 1430 V/cm, and 9050 V/cm ($V/V_T$ = 0.19, 1.7, and 10.5) follow 1/f dependence, with Lorentzian features in the depinning region (Figure 2 (c)). Figure 2 (d) depicts $S_I/I^2$ *vs*. normalized voltage $V/V_T$. The normalized spectral density shows a peak slightly above the depinning threshold. The noise then drops below the normal-carrier limit $S_{IN}/I_N^2 = 1.5 \times 10^{-9}$ $Hz^{-1}$, where $V/V_T \gtrsim 4.1$. Below the normal carrier limit, the noise follows $S_I/I^2 \propto I^m$ with $m = -0.94 \pm 0.27$; it continues to decrease with no saturation to the highest bias we applied.

Orthorhombic $TaS_3$ (*o*-$TaS_3$) undergoes a Peierls transition into a fully gapped CDW state with an energy gap of $2\Delta \approx 0.12$ eV [42, 43, 54]. Figure 3 (a) shows the corresponding transition at $T_P \approx 202$ K, identified by a pronounced peak in the logarithmic temperature derivative of the normalized resistivity, measured at a small current of 1.0 µA. The normalized *I-V* characteristics measured at 150 K are shown in Figure 3 (b). Similar to $NbS_3$, the noise spectra exhibit 1/f-type behavior at electric fields of 4.9 V/cm, 9.4 V/cm, and 57 V/cm ($V/V_T$ = 0.51, 0.99, and 6.0) with the depinning-related Lorentzian features (Figure 3 (c)). The normalized noise spectral density, $S_I/I^2$, is plotted in Figure 3 (d). The noise exhibits a pronounced peak near the depinning threshold, followed by a reduction below the normal-carrier noise limit, $S_{IN}/I_N^2 = 2.2 \times 10^{-8}$ $Hz^{-1}$, once $V/V_T \gtrsim 3.6$. In the high-bias region, the noise follows $S_I/I^2 \propto I^m$ with $m = -1.00 \pm 0.09$. The noise peak at the threshold is consistent with earlier work on bulk crystals of *o*-$TaS_3$, which studied fluctuations of the threshold field [27]. That study has not reported the normalized noise, and a direct comparison for the CDW sliding regime is not possible. Another study of $TaS_3$ nanoribbon reported normalized noise spectral density saturating near the normal-carrier limit [29]. However, prior measurements focused on the near-threshold regime, and it is not clear if the noise reduction would reveal itself at higher biases.

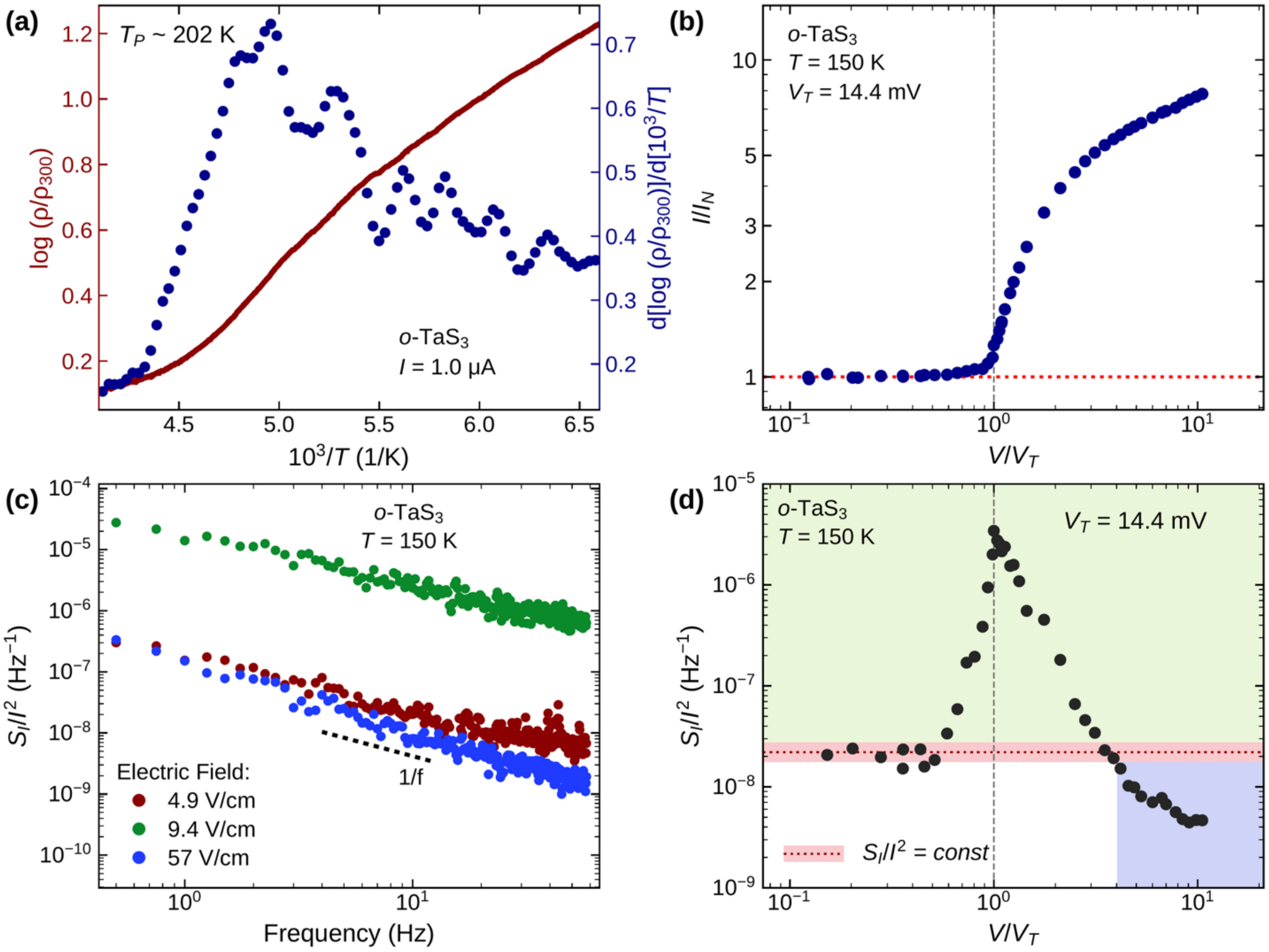

**Figure 3: Electronic transport and noise characteristics of $o$-TaS$_3$ nanowire structure.** (a) Log-normalized resistivity *vs.* $10^3/T$ of a nanowire device, measured at small current, with the differential log resistance, showing a charge-density-wave transition at $T_P$ ~ 202 K. (b) The normalized current, $I/I_N$, vs. normalized voltage, $V/V_T$, measured at 150 K, with $V_T$ = 14.4 mV. (c) The normalized noise spectral density, $S_I/I^2$, as a function of frequency at $V$ = 7.4 mV, 14.2 mV, and 86 mV ($V/V_T$ = 0.51, 0.99, and 6.0), i.e., in the pinned state, in the depinning region, and in the sliding regime. The corresponding electric fields are indicated in the labels. (d) The normalized noise spectral density *vs.* normalized voltage, $V/V_T$. The red band shows the normal-carrier limit, measured at small bias voltage; the blue shaded region indicates the region where the noise is below the normal-carrier limit.

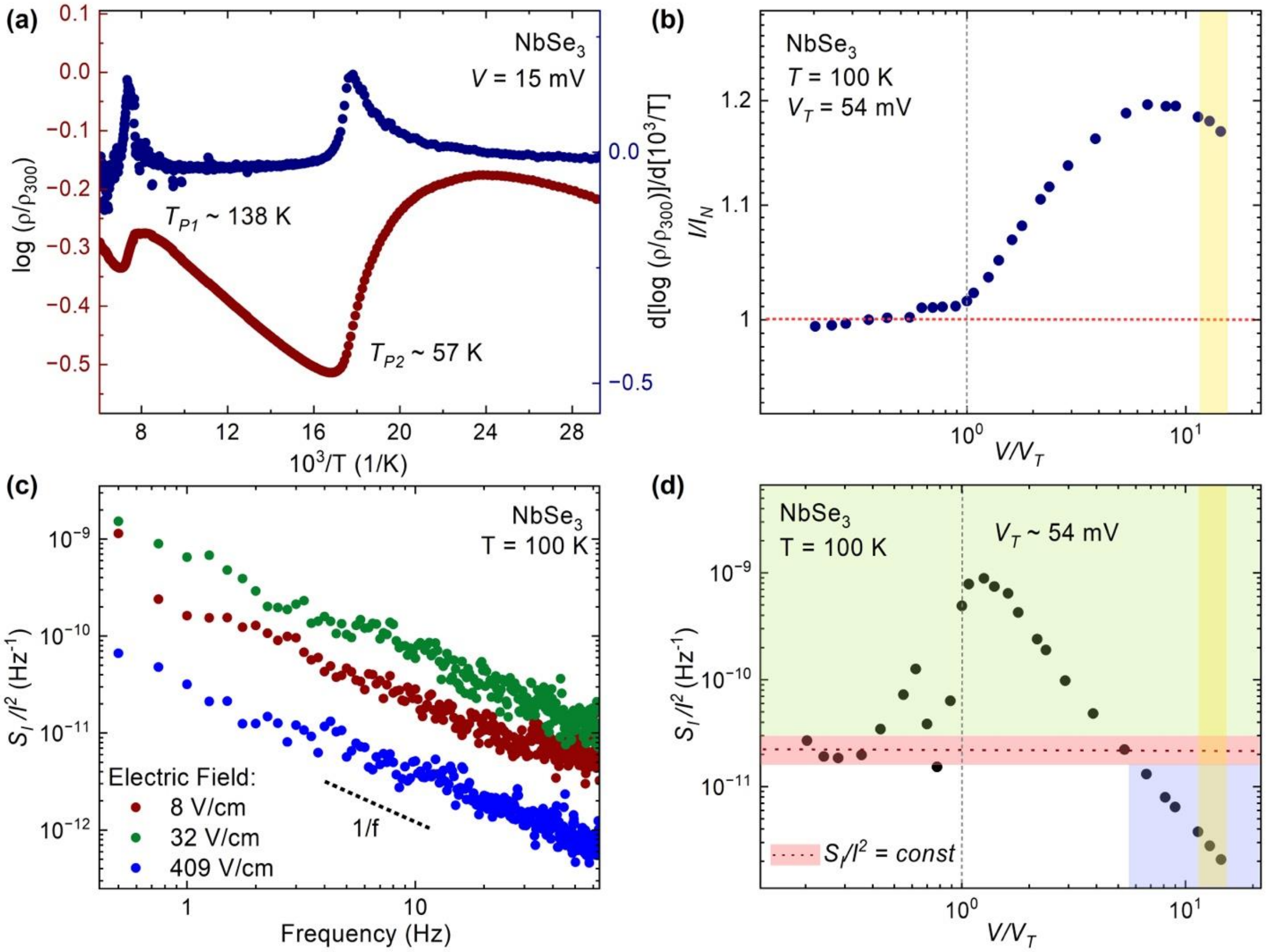

**Figure 4: Electronic transport and noise characteristics of $NbSe_3$ nanowire structure.** (a) Log-normalized resistivity *vs.* $10^3/T$ of a nanowire device, measured at small current, with the differential log resistance, showing two charge-density-wave transitions at $T_{P1}$ ~ 138 K and $T_{P2}$ ~ 57 K. (b) The normalized current, $I/I_N$, vs. normalized voltage, $V/V_T$, measured at 100 K, with $V_T$ = 54 mV. (c) The normalized noise spectral density, $S_I/I^2$, as a function of frequency at $V$ = 12 mV, 49 mV, and 622 mV ($V/V_T$ = 0.22, 0.91, and 11.5), i.e., in the pinned state, in the depinning region, and in the sliding regime. The corresponding electric fields are indicated in the labels. (d) The normalized noise spectral density *vs.* normalized voltage, $V/V_T$. The red band shows the normal-carrier limit, measured at small bias voltage; the yellow band shows a region where local heating starts to reveal itself; the blue shaded region indicates the region where the noise is below the normal-carrier limit.

The next material, $NbSe_3$ exhibits a more complex crystal structure comprising three distinct types of chains, two of which participate in CDW formation. The resulting CDW transition partially gaps the Fermi surface, leaving residual metallic conduction that persists down to the lowest temperatures [33, 34, 43]. Its normalized resistivity, measured upon cooling at 15 mV, decreases with decreasing temperature, characteristic of metallic transport, with distinct resistive humps marking its two Peierls transitions; the logarithmic derivative with respect to $10^3/T$ resolves them at $T_{P1} \approx 138$ K and $T_{P2} \approx 57$ K (Figure 4 (a)). Figure 4 (b) shows the normalized curve, $I/I_{\mathrm{N}}$ vs $V/V_{\mathrm{T}}$. At high normalized bias, $V/V_{\mathrm{T}} > 10$, the ratio $I/I_{\mathrm{N}}$, exhibit a slight downturn following its initial increase in the sliding regime, which likely reflects Joule-heating behavior at high electric field. Below $V/V_{\mathrm{T}} \approx 10$, the local heating is negligible. The normalized current noise spectral density, $S_I/I^2$ follows a 1/f form at electric fields of 8 V/cm, 32 V/cm and 409 V/cm ($V/V_{\mathrm{T}} = 0.22$, 0.91, and 11.5) (Figure 4 (c)). Figure 4 (d) shows the normalized noise spectral density, $S_I/I^2$, as a function of $V/V_{\mathrm{T}}$, which exhibits a characteristic double-peak structure in the CDW depinning region, consistent with earlier observations for this material [55]. The noise reaches its maximum near the depinning threshold, before decreasing below the normal-carrier level, $S_{IN}/I_N^2 = 2.11 \times 10^{-11}$ $Hz^{-1}$, at $V/V_{\mathrm{T}} \gtrsim 5.3$. In the high-bias region, the noise follows $S_I/I^2 \propto I^m$ with $\mathrm{m} = -2.39 \pm 0.02$.

Blue bronze, $K_{0.3}MoO_3$, has a layered crystal structure consisting of slabs of $MoO_6$ octahedra separated by potassium ions. Its quasi-1D electronic character arises from continuous $MoO_6$ chains along the monoclinic *b*-axis. $K_{0.3}MoO_3$ undergoes a Peierls transition from metal to an incommensurate semiconducting CDW state, with a complete gapping of the Fermi surfaces due to the CDW instability [50, 51, 56]. This transition is evidenced by a pronounced anomaly in the normalized resistivity at $T_P \approx 179$ K and a corresponding peak in its logarithmic temperature derivative (Figure 5 (a)). Upon further cooling, the material enters a commensurate CDW phase at $T = 100$ K [49]. The normalized current-voltage characteristics are shown at $T = 120$ K (Figure 5 (b)). The normalized current noise spectral density exhibits a 1/f dependence (Figure 5 (c)) at electric fields of 101 V/cm, 292 V/cm, and 4630 V/cm ($V/V_{\mathrm{T}} = 0.4$ , 1.1, and 18.2). Figure 5 (d) shows $S_I/I^2$ as a function of $V/V_{\mathrm{T}}$. The noise initially remains near the normal-carrier limit, followed by pronounced enhancement, up to four orders of magnitude, in the CDW depinning region. At higher field, where $V/V_{\mathrm{T}} \gtrsim 13$, the total normalized noise decreases below the normal-carrier limit, $S_{IN}/I_N^2 = 5.02 \times 10^{-10}$ Hz$^{-1}$. In the high-bias region, the noise follows $S_I/I^2 \propto I^m$ with $m = -2.10 \pm 0.09$. The corresponding threshold fields, $E_T = V_T/L$, are about 860, 9.6, 36, and 250 V/cm for $NbS_3$, $o$-$TaS_3$, $NbSe_3$, and $K_{0.3}MoO_3$ nanowires, respectively. These values are above those reported for bulk devices, in agreement with the expected scaling with the nanowire cross-sectional area.

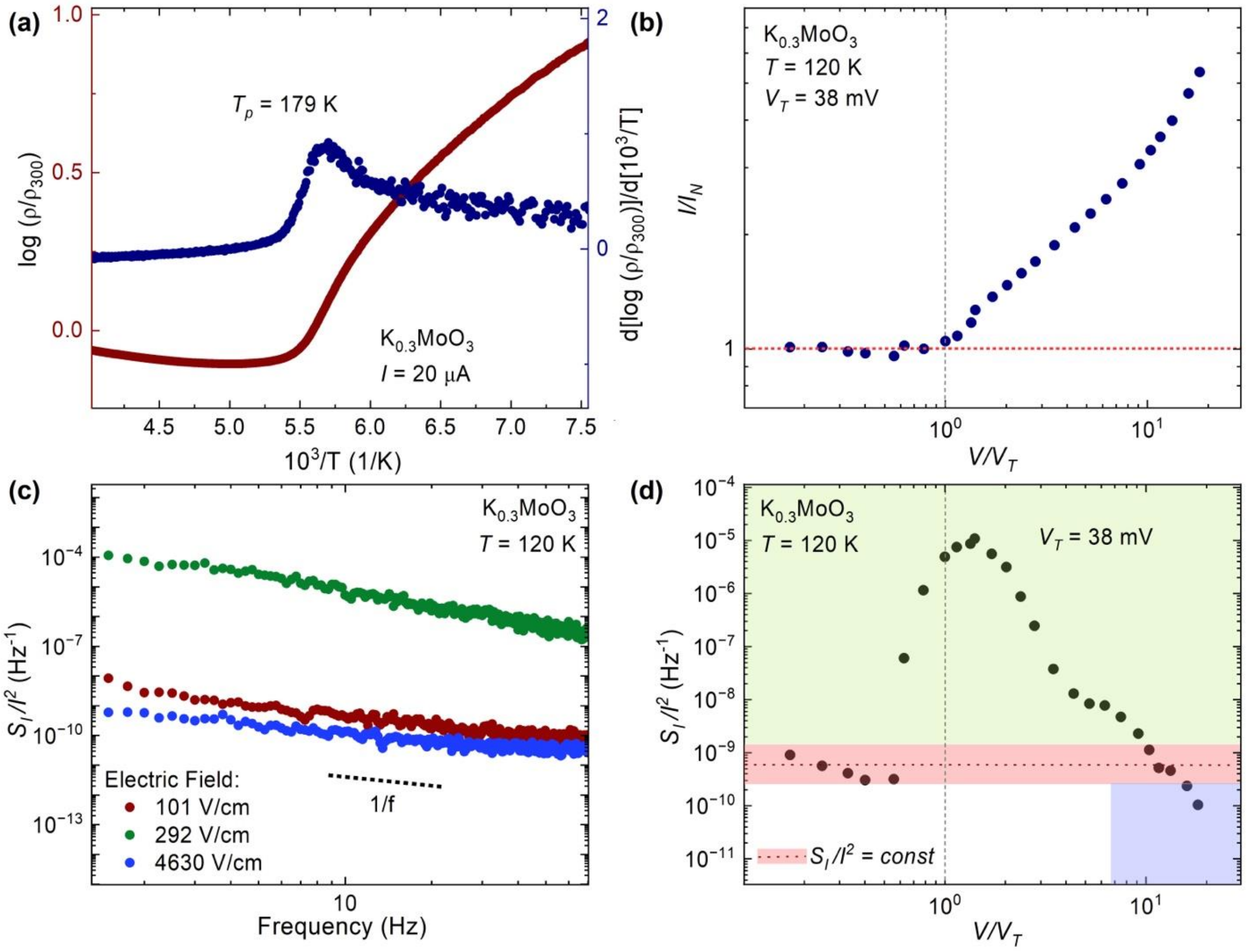

**Figure 5: Electronic transport and noise characteristics of $K_{0.3}MoO_3$ nanowire structure.** (a) Log-normalized resistivity *vs.* $10^3/T$ of a nanowire device, measured at small current, with the differential log resistance, showing a charge-density-wave transition at $T_P$ ~ 179 K. (b) The normalized current, $I/I_N$, vs. normalized voltage, $V/V_T$, measured at 120 K, with $V_T$ = 38 mV. (c) The normalized noise spectral density, $S_I/I^2$, as a function of frequency at $V$ = 15.2 mV, 43.8 mV, and 694.5 mV ($V/V_T$ = 0.4, 1.1, and 18.2), i.e., in the pinned state, in the depinning region, and in the sliding regime. The corresponding electric fields are indicated in the labels. (d) The normalized noise spectral density *vs.* normalized voltage, $V/V_T$. The red band shows the normal-carrier limit, measured at small bias voltage; the blue shaded region indicates the region where the noise is below the normal-carrier limit.

We now turn to the discussion of what the observed noise reduction means, starting with a conventional two-channel transport model in which normal carriers and the sliding CDW condensate contribute to the total current $I = I_N + I_C$. Assuming statistically independent fluctuations, the normalized total-current noise is the sum of the normalized noise contributions of the two channels, weighted by the squares of their respective current fractions. As the collective current increases above the depinning threshold, the relative contribution of normal-carrier fluctuations to the total normalized noise decreases. For statistically independent fluctuations, the normalized total noise is given as:

$$\frac{S_I}{I^2} = \left(\frac{I_N}{I}\right)^2 \frac{S_{I_N}}{I_N^2} + \left(\frac{I_C}{I}\right)^2 \frac{S_{I_C}}{I_C^2}, \tag{1}$$

Here, for simplicity, we are considering the intrinsic noise of the normal charge carriers and the sliding CDW condensate only, leaving out for now the noise peak due to the threshold voltage fluctuations. At high bias, if $I_C/I \rightarrow 1$, the normal-carrier contribution becomes small and $S_I/I^2 \rightarrow S_{I_C}/I_C^2$. According to Eq. (1), to have the experimentally observed noise reduction, the normalized noise of the collective current should be smaller than the normalized noise of normal electrons.

The above considerations do not necessarily imply that we measure the intrinsic CDW noise at high bias. If the intrinsic CDW noise is extremely small, we may still observe threshold-fluctuation noise that decreases with increasing current from its peak value at the CDW depinning point. The threshold-voltage fluctuation noise is an extra noise source, which needs to be added to Eq. (1). It originates from the CDW interaction with the defects and disorder and results in the fluctuations of the depinning voltage [30]. Another possibility is that the intrinsic normalized CDW noise may not be extremely small but itself decrease with increasing collective current, which is proportional to the CDW velocity. This means that unlike $S_I(f)/I^2 \approx constant$ which we expect for the normal carriers $S_{I_C}/I_C^2$ is not constant and decreases with current. The intrinsic fluctuations of the collective current can be related to fluctuations in the CDW sliding velocity, since the collective current is proportional to the temporal rate of change of the CDW phase. The collective current is $I_c = An_cev$, where $A$ is the cross-sectional area of the conductor, $n_c$ is the effective density of the condensed electrons participating in the collective transport, $e$ is the charge of an electron, and $v$ is the CDW velocity. If the condensate density remains approximately the same, one can write for the collective current, $S_{I_C}/I_C^2 = S_\nu/\nu^2$. To summarize, the experimental findings are consistent with two scenarios. First, the measured noise is dominated by fluctuations of the depinning threshold, which become progressively less important as the applied voltage moves farther above the threshold. Second, the measured noise at high bias is related to the intrinsic CDW noise, which reduces with the increasing current. A combination of two scenarios is also possible. No matter which scenario is most relevant for a given material and device, we arrive at noise inhibition within a certain range of biases in the examined CDW conductors.

The observation of low-frequency noise inhibition in all investigated CDW materials suggests that this effect is a characteristic of collective charge transport in the established sliding regime. The selected materials differ substantially in their crystal structures, Peierls transition temperatures, electronic energy gaps, and other CDW properties. Importantly, noise inhibition is observed not only in materials with strongly gapped electronic states but also in $NbSe_3$, where a substantial population of normal carriers remains below the CDW transition. These results show that the emergence of a substantial collective current component, rather than a particular electronic band structure or energy gap, is the principal condition associated with the observed noise inhibition. The reduction of the normalized noise spectral density below its pre-depinning value is noteworthy because CDW conductors have traditionally been associated with enhanced broadband noise. Our measurements reveal pronounced noise peaks near the depinning threshold in all materials, consistent with earlier investigations of CDW dynamics [26-28]. However, the behavior changes qualitatively at higher electric fields, where collective sliding becomes well established. In this regime, the normalized noise decreases and eventually falls below the level measured in the pinned state.

We have previously developed a phenomenological theory of noise in CDW conductors [30]. The derivation assumes a two-fluid model for the total current and the absence of correlations in fluctuations of the current of normal charge carriers and the collective current of the sliding CDW condensate. The total current, $I = I_N + I_C$, consists of the normal current $I_N = G_N V$, and the sliding CDW current [30]:

$$I_C = I_{C1} + I_{C2} = \Gamma_C[(V^2 - V_T^2)^a + (V - V_T)^{2a}]\theta(V - V_T). \quad (2)$$

Here, $\theta(V - V_T)$ is the unit step function that ensures the CDW contribution begins only after depinning, and $a$, $2a$ are effective exponents, capturing the voltage dependence of CDW sliding. The resulting expression for the noise normalized by the current has the form [30]:

$$\frac{\langle \delta I^2 \rangle}{I^2} = \frac{\langle \delta G_N^2 \rangle}{G_N^2} \left( \frac{I_N}{I} \right)^2 + \left\{ \frac{\langle \delta \Gamma_C^2 \rangle}{\Gamma_C^2} \left( \frac{I_C}{I} \right)^2 + \frac{\langle \delta V_T^2 \rangle}{V_T^2} \left[ \frac{2a\Gamma_C}{I} \{ V_T^2 (V^2 - V_T^2)^{a-1} + V_T (V - V_T)^{2a-1} \} \right]^2 \right\} \theta(V - V_T). \tag{3}$$

Despite the complexity of Eq. (3), its physical meaning is rather straightforward. The first term is the noise of the normal current, the second term is the noise due to fluctuations of the generalized CDW conductance, $\Gamma_C$, and the third term is the noise due to fluctuations in the threshold voltage, $V_T$. This is an extra term, associated with “extrinsic” noise, not included in Eq. (1). At large voltages $(V \gg V_T)$, the terms proportional to $\langle \delta {V_T}^2 \rangle / {V_T}^2$ are suppressed (see Ref. [30]). This is in line with the experimental observation of decreasing noise as we move away from $V_T$. The bias dependencies of the weighted normal electron noise and CDW condensate noise are described as $\langle \delta G_N^2 \rangle / G_N^2 \, (I_N^2 / I^2)$ and $\langle \delta \Gamma_C^2 \rangle / \Gamma_C^2 \, (I_C^2 / I^2)$, respectively. They appear as the first and second terms in Eq. (3). They also correspond to the first and second terms in our initial Eq. (1). The total contribution from the threshold fluctuations to the noise contains distinct components within the square brackets, each with a characteristic bias dependence. The model prediction depends on the empirical *I-V* for a given CDW material, as reflected in the generalized conductance $\Gamma_C$ and exponent $a$ in Eq. (2). For typical values of $a \lesssim 1$, at $V \gg V_T$, the theory predicts the noise scaling as $1/I$ [30]. Experimentally, in previous studies of $(TaSe_4)_2I$ and $NbS_3$-II, we observed the noise scaling as ~$1/I$, consistent with the phenomenological theory prediction, expressed by Eq. (2) and Eq. (3), which give $1/I$ as the slowest decaying term, originating from the threshold fluctuation noise [30]. However, this trend may change depending on the material, test structure, and, ultimately, the nature of the dominant fluctuation mechanism, *i.e*., residual threshold fluctuations or intrinsic CDW noise due to the velocity fluctuations of the sliding electron-phonon condensate.

Table II summarizes the noise reduction in the materials studied in this work. It also includes parameters extracted from the data reported for $(TaSe_4)_2I$. After the normalized noise decreases below the pinned-state level, it follows $S_I/I^2 \propto I^m$, with $m = -0.94 \pm 0.27$ and $-1.00 \pm 0.09$ in $NbS_3$, and *o*-$TaS_3$, and $m \approx -2.39$ and $-2.10$ in $NbSe_3$ and $K_{0.3}MoO_3$. The data reported in Ref. [30] for $(TaSe_4)_2I$ and $NbS_3$ also reveal the normalized noise scaling with the slope $m \approx -1$. One can conclude that in $NbS_3$, *o*-$TaS_3$, and $(TaSe_4)_2I$, the current sensitivity to fluctuations in the effective depinning threshold remains sufficiently large that the absolute threshold-induced noise increases with current. This produces the observed approximately $1/I$ normalized dependence, consistent with Eq. (3). In $NbSe_3$ and $K_{0.3}MoO_3$, we observe the dependence closer to $1/I^2$, which may be related to the noise of collective current, $S_{I_C}/I_C^2 = S_v/v^2$. Although the present measurements do not uniquely identify the noise mechanisms, the distinct power-law exponents provide a possible experimental signature for separating their contributions and motivate further investigations of the microscopic origin of noise in sliding electron–phonon condensates. To quantify the noise inhibition, we define the suppression factor, $\mathcal{F} \equiv (S_I/I^2)_{pinned}/(S_I/I^2)_{min-sliding}$, where $(S_I/I^2)_{pinned}$ is the normal-carrier level measured in the low-bias linear region (red band, Figure 2 (d) – 5 (d)) and $(S_I/I^2)_{min-sliding}$ is the lowest normalized noise measured in the sliding regime. In all materials, we used the last bias points with the exception of $NbSe_3$, where we used the last bias point before the onset of local heating (yellow band). Table II also shows the crossing point $V/V_T$ at which $S_I/I^2$ falls below the level in the CDW-pinned state, *i.e*., the normal electron limit. All $\mathcal{F}$ values are lower bounds set by the applied bias. Table II provides valuable information for noise scaling with the current and further theory development, since the trends can be used to distinguish the noise mechanism.

Let us look more closely at the noise reduction factor $\mathcal{F}$. To make notation more compact, we define $s_N \equiv <\delta G_N^2>/G_N^2$ , $s_C \equiv <\delta \Gamma_C^2>/\Gamma_C^2$ , and use the symbol $T(V)$ for the noise term proportional to $<\delta V_T^2>$ in Eq. (3). From Eq. (3), in the pinned region, $I = I_N$, so that $(S_I/I^2)_{pinned} = <\delta G_N^2>/G_N^2 \equiv s_N$. For the minimum noise in the sliding regime, we have

$$\left(\frac{S_I}{I^2}\right)_{min-sliding} = \left[s_N\left(\frac{I_N}{I}\right)^2 + s_C\left(\frac{I_C}{I}\right)^2 + T(V)\right]_{min-sliding} \tag{4}$$

Now,

$$\frac{1}{\mathcal{F}} = \left[\left(\frac{I_N}{I}\right)^2 + \frac{s_C}{s_N}\left(\frac{I_C}{I}\right)^2 + \frac{T(V)}{s_N}\right]_{min-sliding} \geq \left[\left(\frac{I_N}{I}\right)^2\right]_{min-sliding} \tag{5}$$

Thus, we obtain the upper bound for the noise reduction factor.

$$\mathcal{F} \leq \left(\frac{I}{I_N}\right)^2 |_{min-sliding} \tag{6}$$

One can see from Eq. (5) that the upper bound for the noise reduction can be achieved if the intrinsic noise of CDW is significantly lower than the noise of normal electrons, *i.e.* $s_C/s_N << (I_N/I_C)^2$. As one can see in Table II, the noise reduction in all materials except $NbSe_3$ is below the upper bound, consistent with the theory. However, in $NbSe_3$ the noise reduction is larger than the theoretical upper bound. This is likely because the normal electron current extrapolated as $I_N = G_N V$ deviates from its actual value. For $\mathcal{F} = 3.3$, the bound requires $I_N/I \leq 0.55$, whereas the linear extrapolation gives $I_N/I \approx 0.83$. This partially gapped CDW material may have stronger interaction between the sliding CDW and the remaining normal carriers. Prior studies found that CDW motion in $NbSe_3$ significantly modifies the Hall response at low temperatures, indicating interactions between the sliding CDW and normal charge carriers [57, 58]. However, further studies are needed to clarify the mechanism of anomalous noise inhibition.

**Table II: Measured noise characteristics for nanowires of different CDW materials**

| Material | $T$ (K) | Slope, $m$ | $V/V_T$ at crossing | $I/I_N$ at $V_{max}$ | $\mathcal{F}$ at $V_{max}$ | Comments |
| --- | --- | --- | --- | --- | --- | --- |
| $NbS_3$-II | 300 | −0.94 ± 0.27 | 4.1 | 2.46 | 5.3 | This work |
| o-$TaS_3$ | 150 | −1.00 ± 0.09 | 3.6 | 7.82 | 5.0 | This work |
| $NbSe_3$ | 100 | −2.39 ± 0.02 | 5.3 | 1.20 | 3.3* | This work |
| $K_{0.3}MoO_3$ | 120 | −2.10 ± 0.09 | 13 | 5.35 | 4.8 | This work |
| $(TaSe_4)_2I$ | 180 | −1.01 ± 0.04 | 8.8 | 9.90 | 4.2 | Ref. [30] |
| $NbS_3$-II | 300 | −0.82 ± 0.11 | 6.8 | 3.40 | 4.3 | Ref. [30] |

*The $\mathcal{F}$ value is extracted before the yellow-shade region in this material.

Calculation of the noise amplitudes, *i.e.*, $\langle \delta G_N^2 \rangle / G_N^2$ and $\langle \delta \Gamma_C^2 \rangle / \Gamma_C^2$ in Eq. (3), from first principles requires more physical insights into the actual microscopic mechanisms of the fluctuations and detailed knowledge of the material parameters and device characteristics. Here, we attempt to outline the general approach and a possibility that the intrinsic noise of sliding CDW can be significantly lower than the noise of normal charge carriers. Before depinning, the noise can be described by the mobility-fluctuation model developed for conventional metals and graphene [59-61]. In this model, the current fluctuations are due to the fluctuations in the charge carrier mobility, which in turn originate from the fluctuations in the scattering cross-sections of various defects, *e.g*., due to charging and discharging. One can write for this mechanism $S_I/I^2 = S_\mu/\mu^2$. For normal electrons, a fluctuating defect changes the scattering cross-section and hence electron mobility. For a sliding CDW, a fluctuating defect changes the effective frictional or pinning force acting on an extended electron–phonon condensate, producing a fluctuation of the collective velocity. If the condensate density remains approximately the same, one can write for the collective current $S_I/I^2 = S_v/v^2$. The fluctuations in the CDW velocity, $S_v/v^2$, can be, in principle, significantly lower than those in the mobility of normal charge carriers, $S_\mu/\mu^2$. In conventional metallic conductors, fluctuating defects modify electron scattering cross-sections and produce mobility fluctuations that directly modulate the electrical current. In contrast, the current carried by a sliding CDW is determined by the collective phase dynamics of the electron–phonon condensate. Local fluctuations of the pinning potential can perturb the sliding velocity, but the elastic stiffness of the CDW phase couples spatially–separated regions and energetically penalizes nonuniform deformations. As a result, the response to local fluctuating defects may be distributed over spatially correlated regions, reducing their contribution to the fluctuations of the total collective current. Although a quantitative microscopic theory remains to be developed, the collective character of CDW transport provides a plausible physical basis for a relatively small intrinsic noise contribution.

From an applications perspective, the results suggest that sliding CDWs could offer an unconventional approach to low-noise electrical signal transmission. Unlike strategies based primarily on reducing disorder or improving carrier mobility, this approach exploits the correlated nature of the charge-transport state itself. Suppressing electrical noise is particularly important for nanoscale interconnects, where improving the signal-to-noise ratio can enhance signal integrity, detection sensitivity, and the reliability of electronic circuits [62]. While recent research has explored unconventional materials, including topological semimetals [63-65], as potential alternatives to conventional metallic interconnects, collective charge transport in CDW materials may offer a fundamentally different route to improving electrical signal quality through intrinsic noise suppression. Quasi-1D CDW nanowires are particularly interesting because their small dimensions are compatible with nanoscale device architectures. However, practical applications will require further evaluation of power dissipation, operating temperature, current-carrying capability, and noise performance under realistic circuit conditions. The present findings establish a physical basis for exploring collective electron–phonon transport as a possible alternative to conventional charge transport in specialized low-noise electronic interconnects.

## 3. Conclusions

We demonstrated low-frequency electronic noise inhibition in nanowire conductors made of four distinct quasi-1D CDW materials: $NbS_3$, *o*-$TaS_3$, $NbSe_3$, and $K_{0.3}MoO_3$. Despite substantial differences in their electronic structures, energy gaps, and CDW transition temperatures, all materials exhibit a common noise evolution: pronounced enhancement near the depinning threshold, followed by a strong reduction in the normalized current noise spectral density as collective CDW transport becomes established. The normalized noise decreases below its pre-depinning level and continues to decline with increasing bias over the investigated range. The observed noise inhibition is consistent with a reduced relative contribution of normal-carrier fluctuations as collective transport develops, together with weak intrinsic fluctuations of the sliding electron–phonon condensate. The collective phase stiffness may reduce the sensitivity of the condensate to local fluctuating disorder, while residual depinning-threshold fluctuations can also contribute to the measured noise. The distinct current-scaling dependences observed in the studied materials provide experimental constraints for future microscopic theories of noise in sliding CDWs. Our findings establish collective CDW transport as a promising platform for investigating fundamental noise processes in correlated electronic systems and suggest opportunities for developing unconventional low-noise interconnects.

## Acknowledgments

The work at UCLA was supported, in part, by the Vannevar Bush Faculty Fellowship (VBFF) to A.A.B. under the Office of Naval Research (ONR) contract N00014-23-1-2898 on One-Dimensional Quantum Materials and by the National Science Foundation (NSF) Division of Materials Research (DMR) award 2610404 on Phonon-Engineered Topological Conductors. The work at UCR and the University of Georgia was supported, in part, *via* the subcontracts of the ONR project N00014-23-1-2898. The nanofabrication of the test structures was performed at the California NanoSystems Institute (CNSI).

## Author Contributions

A.A.B. conceived the idea of the experiments, coordinated the project, and led the theoretical data analysis. J.O.B. and M.T. fabricated the nanowire test structures, conducted electronic transport and noise measurements, and contributed to data analysis. R.K.L. and S.G. contributed to noise data analysis. N.S. and T.O. prepared and characterized the $NbS_3$, $TaS_3$, and $K_{0.3}MoO_3$ crystals. T.T.S. supervised material synthesis and contributed to materials characterization. All authors participated in the manuscript preparation.

## Competing Interests

The authors declare no competing interests.

## The Data Availability Statement

The data that support the findings of this study are available from the corresponding author upon reasonable request.

## 4. Experimental Section

**4.1 Test Structure Fabrication**: Crystal preparation details are provided in the Supporting Information. Nanowire test structures were prepared by mechanically exfoliating the crystals onto $Si/SiO_2$ substrates with a 300 nm thermal oxide. The selected exfoliated wires were capped with *h*-BN to provide protection from environmental exposure, using a dry transfer method. Four-probe electrode patterns were defined by electron-beam lithography; after development, the exposed regions were briefly etched with $SF_6$ plasma to selectively remove the *h*-BN, and Ti/Au contacts of 10 nm / 80 nm were deposited by electron-beam evaporation, followed by lift-off. The resulting channels had thicknesses of ~10 to 100 nm and lengths of ~1 to 15 µm. Channel length × width: $NbS_3$ 1 µm × 50 nm, *o*-$TaS_3$ 15 µm × 100 nm, $NbSe_3$ 15.2 µm × 264 nm, $K_{0.3}MoO_3$ 1.5 µm × 3.73 µm. The contact resistance was separated from the channel resistance by comparing two-probe and four-probe measurements.

**4.2 Transport and Noise Measurements:** The transport characteristics were measured in a cryogenic probe station (Lakeshore TTPX) under high vacuum (about $10^{-5}$ torr) using a semiconductor parameter analyzer. Additional transport measurements at liquid helium temperatures were performed using a Quantum Design Dynacool system. The resistance versus temperature was recorded at a small constant bias in the linear regime under automated temperature control. The current-voltage characteristics were measured in two-probe and four-probe configurations; for the four-probe middle channel, a constant current was forced through the outer two contacts while the voltage drop was measured across the inner two. The differential resistance was obtained by numerical differentiation of the measured current-voltage curves. The low-frequency noise characteristics were measured with the device under test in the same cryogenic probe station at controlled temperature. The device was connected with a load resistor and a low-noise DC battery in a voltage-divider circuit, with the bias set by a potentiometer. The voltage fluctuations at the output were amplified by a low-noise preamplifier and converted to a voltage spectral density, $S_V$, by a dynamic signal analyzer (Photon+). $S_V$ was converted into the current spectral density, $S_I$, using $S_{\mathrm{I}} = (S_{\mathrm{V}}/g^2)[(R_{\mathrm{L}} + r_{\mathrm{d}})/(R_{\mathrm{L}}r_{\mathrm{d}})]^2$, where $g$ is the preamplifier gain, $R_{\mathrm{L}}$ is the load resistance, and $r_{\mathrm{d}} = \mathrm{d}V_{\mathrm{D}}/\mathrm{d}I$ is the small-signal differential resistance of the device at the bias point, and $V_{\mathrm{D}}$ is the voltage across the device. The normalized current noise spectral density was characterized by its geometric mean over the frequency interval of 4 Hz – 25 Hz. This approach provides a representative broadband noise level while reducing sensitivity to individual spectral features and deviations from the ideal $1/f$ behavior. The same frequency interval and averaging procedure were used for all bias conditions. The current-dependent noise trends and extracted scaling exponents were verified to be consistent with those obtained at a fixed frequency of 10 Hz. More details on our methods for nanowire characterization and measurement procedures can be found in the Supporting Information and Refs. [53-55, 66-67].